\documentclass[11pt,a4paper]{article}
\usepackage[left=22mm,right=22mm,top=21mm,bottom=20mm,headheight=21pt,headsep=8pt]{geometry}
\usepackage{graphicx,booktabs,amsmath,amssymb,fancyhdr,microtype,needspace,titlesec,xcolor,hyperref,caption}
\usepackage[T1]{fontenc}
\usepackage{lmodern}

\DeclareUnicodeCharacter{2212}{\ensuremath{-}}
\newcommand{\AuthorMetadata}{Xinbei Li, Yumiao Li, Yaoyuan Yan, Yue Qu, Haoyang Han, Yichen Bao, Haoxiang Jie}
\newcommand{\PaperAuthors}{%
  Xinbei Li\textsuperscript{1}\hspace{0.65em}
  Yumiao Li\textsuperscript{1}\hspace{0.65em}
  Yaoyuan Yan\textsuperscript{1}\hspace{0.65em}
  Yue Qu\textsuperscript{2}\hspace{0.65em}
  Haoyang Han\textsuperscript{3}\hspace{0.65em}
  Yichen Bao\textsuperscript{4}\hspace{0.65em}
  Haoxiang Jie\textsuperscript{1}}
\newcommand{\PaperAffiliation}{%
  \textsuperscript{1}AI Lab, Country Garden Services Group\quad
  \textsuperscript{2}Tongji University\quad
  \textsuperscript{3}Independent Researcher\quad
  \textsuperscript{4}University of Ottawa}
\newcommand{\AuthorEmails}{%
  \href{mailto:yyzlqsm@outlook.com}{yyzlqsm@outlook.com}\quad
  \href{mailto:liyumiao02@bgyfw.com}{liyumiao02@bgyfw.com}\quad
  \href{mailto:ybao024@uottawa.ca}{ybao024@uottawa.ca}}

\definecolor{navy}{HTML}{162F44}
\definecolor{sea}{HTML}{096B61}
\definecolor{ink}{HTML}{182636}
\definecolor{grey}{HTML}{536B7A}
\hypersetup{hidelinks,bookmarksnumbered=true,pdftitle={REFRAIN: Recognition-Guided Supervision Curation from Diverse Speech Enhancement Teachers},pdfauthor={\AuthorMetadata}}
\renewcommand{\headrulewidth}{.35pt}
\renewcommand{\headrule}{\hbox to\headwidth{\color{grey!50}\leaders\hrule height\headrulewidth\hfill}}
\titleformat{\section}{\sffamily\large\bfseries\color{navy}}{}{0em}{}
\titleformat{\subsection}{\sffamily\normalsize\bfseries\color{navy}}{}{0em}{}
\titlespacing*{\section}{0pt}{10pt plus 2pt}{4pt}
\titlespacing*{\subsection}{0pt}{8pt plus 1pt}{3pt}
\renewcommand{\arraystretch}{1.10}
\begin{document}
\color{ink}
\lefthyphenmin=3\righthyphenmin=3\hyphenpenalty=120
\markboth{Recognition-guided speech enhancement}{}
\thispagestyle{plain}

\begin{center}\color{navy}\sffamily\bfseries\fontsize{17}{21}\selectfont REFRAIN: Recognition-Guided Supervision Curation\\from Diverse Speech Enhancement Teachers\par
\vspace{5pt}
{\normalfont\fontsize{11.5}{14}\selectfont\PaperAuthors\par}
{\normalfont\fontsize{10}{12}\selectfont\PaperAffiliation\par}
{\normalfont\sffamily\fontsize{9}{11}\selectfont\color{sea}\AuthorEmails\par}
\end{center}

{\noindent\centering\sffamily\bfseries\color{navy}Abstract\par}
\begin{list}{}{\setlength{\leftmargin}{15pt}\setlength{\rightmargin}{15pt}\setlength{\topsep}{4pt}}\item\small Quality-oriented speech enhancement (SE) may improve perceptual quality while degrading automatic speech recognition (ASR). In narrowband (8 kHz) telephone applications, paired clean references are often unavailable and transcription supervision is limited. We propose REFRAIN (Recognition-First Ranking and Integration), a streaming SE method that separates the acquisition of diverse enhancement behaviours from recognition-guided supervision curation. A pretrained general-purpose teacher, three objective-specific teachers independently fine-tuned with different reference-free quality rewards and a learned near-identity teacher provide candidate behaviours. For each transcribed training utterance, we select the teacher with the lowest Qwen3-ASR error, using quality scores to break ties. We exclude utterances for which all teachers perform worse than the unprocessed input. A single streaming student learns the selected behaviours through on-policy velocity distillation. Inference requires neither ASR nor teacher selection. On real-world Mandarin telephone speech, REFRAIN yields lower corpus-level tone-free Pinyin initial–final error rate (micro-PER) estimates than the input and all five teachers on the development and test sets under Qwen3-ASR, which also guides checkpoint selection. This holds for both full-utterance and streaming enhancement. With full-utterance enhancement, all six reported external recognisers yield lower test micro-PER and all four reference-free quality scores improve on both sets.\end{list}

\Needspace{6\baselineskip}\section*{1. Introduction}\phantomsection\addcontentsline{toc}{section}{1. Introduction}

Speech enhancement (SE) aims to recover the target speech signal from noisy observations by suppressing background noise. Diffusion models (Richter et al., 2023) and flow matching (Lee et al., 2025) have introduced new approaches to generative SE. In applications that aim to improve automatic speech recognition (ASR), however, gains in perceptual quality do not necessarily translate into better recognition performance (Wang et al., 2021). Enhancement-induced artefacts can distort acoustic cues relevant to recognition and may be more detrimental to ASR than residual background noise (Iwamoto et al., 2022).

One line of research incorporates recognition objectives into enhancement training through joint optimisation of SE and ASR models (Iwamoto et al., 2024), reinforcement learning with recognition feedback (Shen et al., 2019), or differentiable approximations of recognition error rates (Sawata et al., 2022). These methods use recognition feedback to update the enhancement model. A complementary line of work seeks to preserve recognition-relevant information in the original observation. Approaches include adding a fraction of the observation to the enhanced signal (Iwamoto et al., 2022), adaptively mixing the two signals (Wang et al., 2024), and switching between them for overlapping speech recognition (Sato et al., 2021, 2022).

Reward-based post-training has been explored for both perceptual quality and recognition accuracy. FlowSE-GRPO (Wang et al., 2026) applies group relative policy optimisation to flow-matching models. The authors find that optimising speaker similarity or SpeechBERTScore alone can lower DNSMOS. Richter et al. (2026) use reference transcripts to adapt generative SE models through Reinforce Adjoint Matching (RAM). On real CHiME-4 recordings, they report lower word error rates (WER) without a decline in the reported non-intrusive quality scores.

Knowledge distillation offers a way to combine the capabilities of independently trained specialists. In SE, Hao et al. (2020) assign teachers specialised for different signal-to-noise ratio (SNR) ranges according to the input SNR. In text-to-image generation, Flow-OPD (Fang et al., 2026) assigns teachers by task and distils flow-matching models trained with different rewards into a single student through on-policy velocity distillation. In these studies, the input SNR or task category guides teacher assignment. For recognition-oriented SE, the question is how to identify the most suitable teacher for each utterance.

In recognition-oriented speech enhancement, the teacher yielding the highest perceptual quality score for a given utterance may not be the one that minimises recognition error. In our telephone speech setting, paired clean references are unavailable, and manually transcribed speech is limited compared with untranscribed recordings. Different reference-free quality objectives provide a means of exploring diverse enhancement behaviours using untranscribed speech. The available transcripts can then be used to evaluate how these behaviours affect recognition and determine which of them should provide supervision for individual utterances.

We propose REFRAIN (Recognition-First Ranking and Integration), a streaming speech enhancement method based on Stream.FM (Welker et al., 2026). The key idea is to leverage diverse enhancement behaviours acquired under different objectives and use limited transcription supervision to identify which of these behaviours the student should learn from for each utterance. The teacher pool comprises a pretrained general-purpose teacher, three objective-specific teachers independently fine-tuned with different reference-free quality rewards and a near-identity teacher trained to preserve the input. For each transcribed training utterance, we retain teachers whose recognition error does not exceed that of the unprocessed input. We select the teacher with the lowest error, using quality scores only to resolve ties. We exclude utterances with no eligible teacher. Inspired by Flow-OPD (Fang et al., 2026), we use on-policy velocity distillation to integrate the selected behaviours into a single streaming student. Neither ASR nor teacher selection is required at inference.

We evaluate REFRAIN on real-world Mandarin telephone speech. Qwen3-ASR guides teacher assignment and development-set checkpoint selection. Under Qwen3-ASR, the reference student yields lower micro-PER estimates than the unprocessed input and each teacher on both the development and test sets with either full-utterance or streaming enhancement. With full-utterance enhancement, test micro-PER estimates also decrease for all six reported external recognisers, none of which participates in training or checkpoint selection. All four reference-free quality scores improve on both sets. We also examine how often enhancement introduces errors in utterances with zero initial PER.

\Needspace{6\baselineskip}\section*{2. Related Work}\phantomsection\addcontentsline{toc}{section}{2. Related Work}

\Needspace{5\baselineskip}\subsection*{2.1 Generative and Streaming Speech Enhancement}\phantomsection\addcontentsline{toc}{subsection}{2.1 Generative and Streaming Speech Enhancement}

Discriminative speech enhancement methods typically learn a direct mapping from noisy observations to estimates of clean speech or time-frequency masks. Generative approaches can instead model the conditional distribution of clean speech given the noisy observation. Richter et al. (2023) formulate speech enhancement and dereverberation within a score-based diffusion framework, in which clean speech is progressively recovered through a reverse diffusion process conditioned on the noisy observation. The iterative nature of diffusion-based sampling, however, can introduce substantial computational costs, posing challenges for latency-sensitive applications (Wang et al., 2025; Welker et al., 2026).

Flow matching (FM) provides an alternative formulation for generative speech enhancement by learning a time-dependent velocity field that defines a continuous transformation between source and target distributions (Lee et al., 2025; Wang et al., 2025). The use of fewer sampling steps offers the potential to reduce inference costs. Stream.FM (Welker et al., 2026) further extends flow-based generative speech restoration to real-time applications through a frame-causal architecture. For speech enhancement, it combines a deterministic predictor that produces an initial speech estimate with a conditional flow-matching model that performs generative refinement. REFRAIN adopts this architecture and retains its streaming inference procedure while focusing on recognition-guided supervision curation.

\Needspace{5\baselineskip}\subsection*{2.2 Recognition-Oriented Enhancement and Processing Distortions}\phantomsection\addcontentsline{toc}{subsection}{2.2 Recognition-Oriented Enhancement and Processing Distortions}

The impact of speech enhancement on downstream recognition has been investigated through the analysis of different types of enhancement errors. Iwamoto et al. (2022) decompose enhancement errors into residual noise and artefact components using orthogonal projection, identifying artefacts as the primary cause of ASR performance degradation in their experiments. Araki et al. (2023) extend this analysis to human listening tests and observe that artefacts also have a greater impact on human intelligibility than residual noise. Furthermore, Iwamoto et al. (2024) observe that fine-tuning the enhancement front-end with an ASR objective can reduce enhancement-induced artefacts while allowing more residual noise. These findings suggest that stronger noise suppression alone does not necessarily lead to better recognition performance.

Several approaches have been investigated to incorporate downstream recognition objectives into speech enhancement. Wang et al. (2021) introduce task-aware warping factors to control the balance between speech preservation and noise suppression during training and to adjust enhancement strength for different downstream tasks during inference. Joint optimisation of enhancement and recognition models provides another approach by allowing recognition losses to guide the training of the enhancement front-end (Iwamoto et al., 2024). Alternatively, Lee et al. (2024) employ knowledge distillation to transfer information from a pretrained ASR model to an enhancement model using acoustic tokens obtained through clustering of ASR encoder representations.

When access to the internal representations or gradients of an ASR system is restricted, recognition feedback can also be incorporated through reinforcement learning or surrogate objectives. Shen et al. (2019) employ reinforcement learning to optimise speech enhancement using recognition results as rewards. Sawata et al. (2022) train a neural network to approximate the character error rate (CER) obtained from a black-box acoustic model, providing a differentiable objective for enhancement optimisation. REFRAIN similarly requires no access to the internal representations or gradients of the recogniser. In our approach, recognition outcomes are evaluated offline to determine teacher eligibility and assignment for individual training utterances. The resulting supervision guides student training through on-policy velocity distillation, without requiring ASR feedback within the student optimisation loop.

\Needspace{5\baselineskip}\subsection*{2.3 Input Preservation and Enhancement Selection}\phantomsection\addcontentsline{toc}{subsection}{2.3 Input Preservation and Enhancement Selection}

One approach to mitigating enhancement-induced artefacts is to retain information from the observation through signal-level post-processing. Iwamoto et al. (2022) investigate observation adding (OA), which adds a scaled copy of the observed signal to the enhanced output. For the interpolation form of OA, Ochiai et al. (2024) show that the signal-to-artefact ratio increases monotonically with the weight of the observation when the observed and enhanced signals have a positive inner product. They also report recognition gains in their experiments. Wang et al. (2024) introduce a lightweight bridge module that adapts the mixing coefficient based on spectral similarity between the two signals, without access to the downstream recogniser during training.

Another approach to input preservation is to selectively determine whether enhancement should be applied. In the context of overlapping speech recognition, Sato et al. (2021) propose a rule-based switching mechanism that selects between the observed mixture and enhanced speech according to the estimated signal-to-interference ratio (SIR) and signal-to-noise ratio (SNR). Sato et al. (2022) subsequently introduce a learning-based switching mechanism trained with utterance-level labels derived from the relative recognition performance of the observed and enhanced signals. The predicted posterior probabilities are used at inference to either select one of the two signals or determine their mixing weights.

REFRAIN shares the motivation of preserving the observed signal when enhancement may be detrimental to recognition. In our framework, input preservation is represented by a learned near-identity teacher within the pool of enhancement models. The student can learn this behaviour from the utterances assigned to that teacher, without a separate switching or mixing module at inference.

\Needspace{5\baselineskip}\subsection*{2.4 Learning from Real Recordings and Reward-Based Post-Training}\phantomsection\addcontentsline{toc}{subsection}{2.4 Learning from Real Recordings and Reward-Based Post-Training}

The limited availability of paired clean references poses a challenge for adapting speech enhancement models to real-world recordings. MetricGAN (Fu et al., 2019) introduces an adversarial learning framework in which a discriminator approximates black-box evaluation metrics to guide enhancement optimisation. Building upon this framework, MetricGAN-U (Fu et al., 2022) employs non-intrusive speech quality metrics, enabling model training using noisy speech alone. An alternative approach is to construct pseudo-targets through self-training. RemixIT (Tzinis et al., 2022) uses a pretrained teacher to estimate speech and noise components from in-domain recordings, which are subsequently remixed to generate training pairs for a student model.

Recent studies have explored preference optimisation and reinforcement learning for the post-training of generative speech enhancement models. Li et al. (2026) employ direct preference optimisation (DPO) to align speech enhancement language models with perceptual preferences derived from UTMOS predictions. FlowSE-GRPO (Wang et al., 2026) compares single-metric rewards with a composite reward combining DNSMOS with two reference-based measures, speaker similarity and SpeechBERTScore. Berdoz et al. (2026) use Group Sequence Policy Optimisation (GSPO) with a composite reward based on DNSMOS, UTMOS and WER. In their listening tests, participants preferred the baseline to the model optimised for DNSMOS alone.

For recognition-oriented post-training on real recordings, Richter et al. (2026) adapt Reinforce Adjoint Matching to generative speech enhancement. Their method uses utterance-level WER rewards derived from reference transcripts to construct training targets for a pretrained flow-matching model, without requiring paired clean speech or gradients through the ASR model. Experiments on real CHiME-4 recordings demonstrate improvements in recognition performance without degradation in the reported non-intrusive speech quality metrics.

REFRAIN explores a complementary use of transcription supervision in generative speech enhancement. We use distinct reference-free quality rewards to explore diverse enhancement behaviours on untranscribed recordings. Limited transcription supervision is subsequently used to determine which behaviours the student should learn from for each utterance.

\Needspace{5\baselineskip}\subsection*{2.5 Selective Distillation and Multi-Teacher Supervision}\phantomsection\addcontentsline{toc}{subsection}{2.5 Selective Distillation and Multi-Teacher Supervision}

Knowledge distillation has been explored in speech enhancement for model compression and adaptation to real-world recordings. Thakker et al. (2022) employ knowledge distillation to transfer the capabilities of personalised speech enhancement models to computationally more efficient students. They further combine distillation with an auxiliary ASR loss to exploit noisy recordings without clean references. Wang et al. (2022) propose a text-informed knowledge distillation framework in which a teacher model leverages reference transcripts to generate enhanced speech as pseudo-targets for real recordings. These pseudo-targets, together with paired synthetic data, are used to train an audio-only enhancement student.

Selective knowledge distillation has also been explored in speech enhancement and recognition. DISPATCH (Kim and Choi, 2026) selectively distils knowledge from spectrogram regions based on the difference between teacher and student reconstruction errors. In ASR, Gao et al. (2021) investigate multi-teacher distillation using recognition error rates for batch-level teacher weighting and utterance-level teacher selection.

For flow-matching models, Flow-OPD (Fang et al., 2026) introduces an on-policy distillation framework that consolidates independently trained specialists into a unified student. During distillation, the student generates its own sampling trajectories, and task-specific teachers provide velocity supervision at states visited by the student. In REFRAIN, all teachers address the same enhancement task. We assign a teacher to each retained utterance by comparing the recognition outcomes of its candidate enhancements.

\Needspace{6\baselineskip}\section*{3. Method}\phantomsection\addcontentsline{toc}{section}{3. Method}

\Needspace{5\baselineskip}\subsection*{3.1 Overview}\phantomsection\addcontentsline{toc}{subsection}{3.1 Overview}

REFRAIN uses untranscribed and transcribed recordings at different stages (Figure 1). We first adapt a general-purpose enhancer under different objectives to obtain diverse candidate behaviours. On transcribed training utterances, offline ASR determines teacher eligibility and identifies the lowest-error candidates. Quality scores resolve ties among these candidates. During distillation, the assigned teacher supplies velocity predictions along the student’s own trajectory.

\begin{figure}[!ht]\centering\includegraphics[width=.99\linewidth]{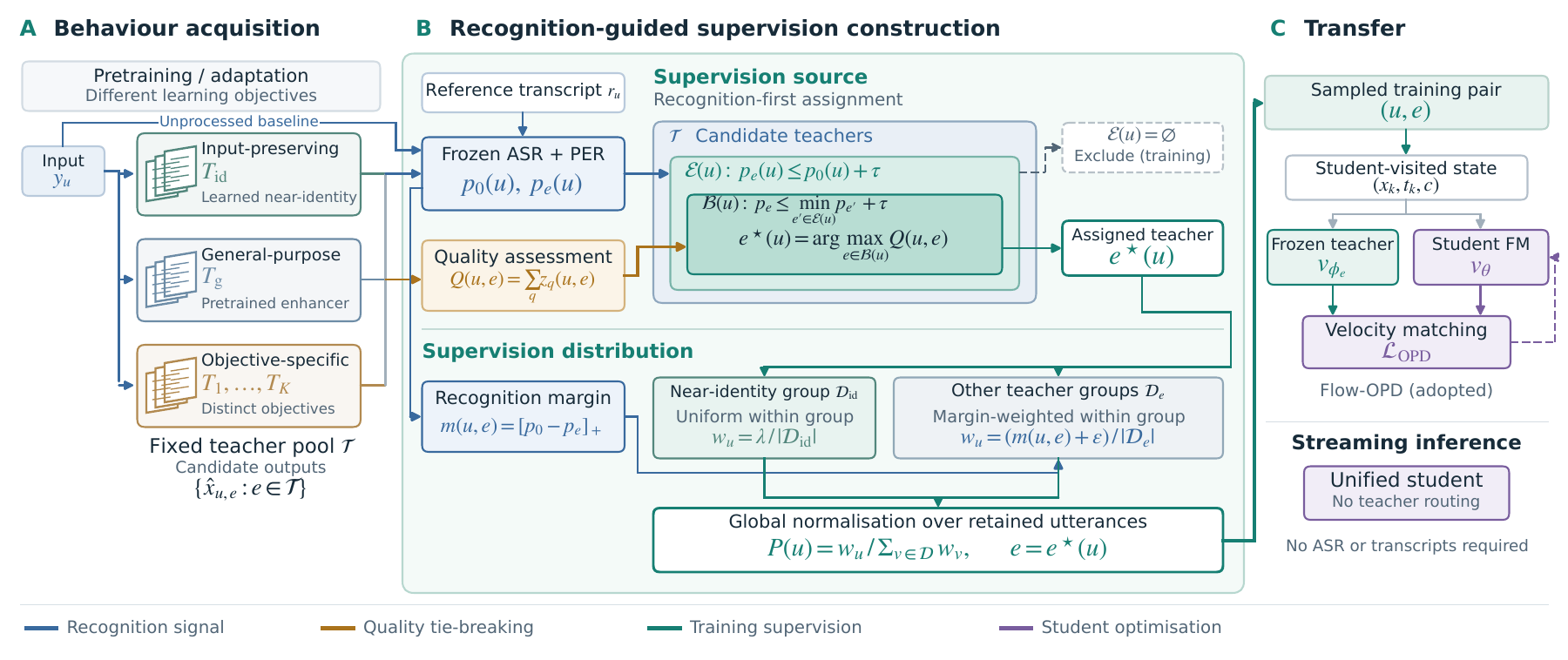}\caption{REFRAIN uses offline ASR to assign teachers and reference-free quality scores to break ties. Each group $\mathcal{D}_e$ contains the utterances assigned to teacher $e$. Sampling weights are normalised over all retained utterances (Section 3.4). Only the student is needed at inference.}\end{figure}

\Needspace{5\baselineskip}\subsection*{3.2 Acquiring Diverse Enhancement Behaviours}\phantomsection\addcontentsline{toc}{subsection}{3.2 Acquiring Diverse Enhancement Behaviours}

All five teachers share the two-stage Stream.FM architecture (Welker et al., 2026). A frame-causal predictor produces an initial estimate from the noisy observation. A conditional flow model then refines this estimate. We retain the pretrained model as one teacher and initialise the other four from the same checkpoint. We freeze the predictor throughout adaptation.

\Needspace{8\baselineskip}

We fine-tune three flow models independently on untranscribed telephone speech using group relative policy optimisation (GRPO, Shao et al., 2024). Each model uses a different reference-free reward derived from NISQA (Mittag et al., 2021), SCOREQ (Ragano et al., 2024) or UTMOS (Saeki et al., 2022). This stage requires neither paired clean recordings nor transcripts. We subsequently evaluate all three teachers using the same recognition criterion.

The fifth teacher represents input preservation. Since the predictor has already processed the observation, omitting flow refinement would return the predictor estimate. We therefore fine-tune the flow model with the observed waveform itself as the target. The resulting mapping is approximately identity, and we evaluate its output under the same eligibility rule as the other teachers.

\Needspace{5\baselineskip}\subsection*{3.3 Recognition-Guided Teacher Assignment}\phantomsection\addcontentsline{toc}{subsection}{3.3 Recognition-Guided Teacher Assignment}

For each transcribed training utterance $u$, we use a fixed recogniser to transcribe the unprocessed observation and the output of each teacher $j$ in the pool $\mathcal{T}$. We score all hypotheses against the same reference transcript. Let $p_0(u)$ and $p_j(u)$ denote the respective utterance-level Pinyin initial–final error rates (PER), as defined in Section 4.3. We retain the eligible teachers

\[
\mathcal{E}(u)=\{j\in\mathcal{T}\mid p_j(u)\le p_0(u)+\tau\},
\qquad \tau=10^{-6}.
\]

We use $\tau=10^{-6}$ solely as a numerical tolerance for floating-point comparisons when checking eligibility and identifying ties. If no teacher is eligible, we exclude the utterance from distillation. Otherwise, we identify the eligible teachers with the lowest PER,

\[
\mathcal{B}(u)=\{j\in\mathcal{E}(u)\mid p_j(u)\le \min_{i\in\mathcal{E}(u)}p_i(u)+\tau\}.
\]

A unique minimum determines the assignment directly. To resolve a tie, we use four reference-free scores, namely DNSMOS P.835 background quality (BAK, Reddy et al., 2022), NISQA, SCOREQ and UTMOS. For each metric $q$, we estimate its mean $\mu_q$ and standard deviation $\sigma_q$ over all teacher outputs on the transcribed training set, excluding the unprocessed inputs. With $s_q(u,j)$ denoting the score of teacher $j$, we assign

\[
j^\star(u)=\arg\max_{j\in\mathcal{B}(u)} Q(u,j),
\qquad Q(u,j)=\sum_q\frac{s_q(u,j)-\mu_q}{\sigma_q}.
\]

For example, if the unprocessed input has zero PER, only teachers that preserve this outcome remain eligible. If several qualify, quality decides which of them supervises the student. Figure 2 illustrates three decisions on the training set.

\begin{figure}[p]\centering\includegraphics[height=.855\textheight,width=\linewidth,keepaspectratio]{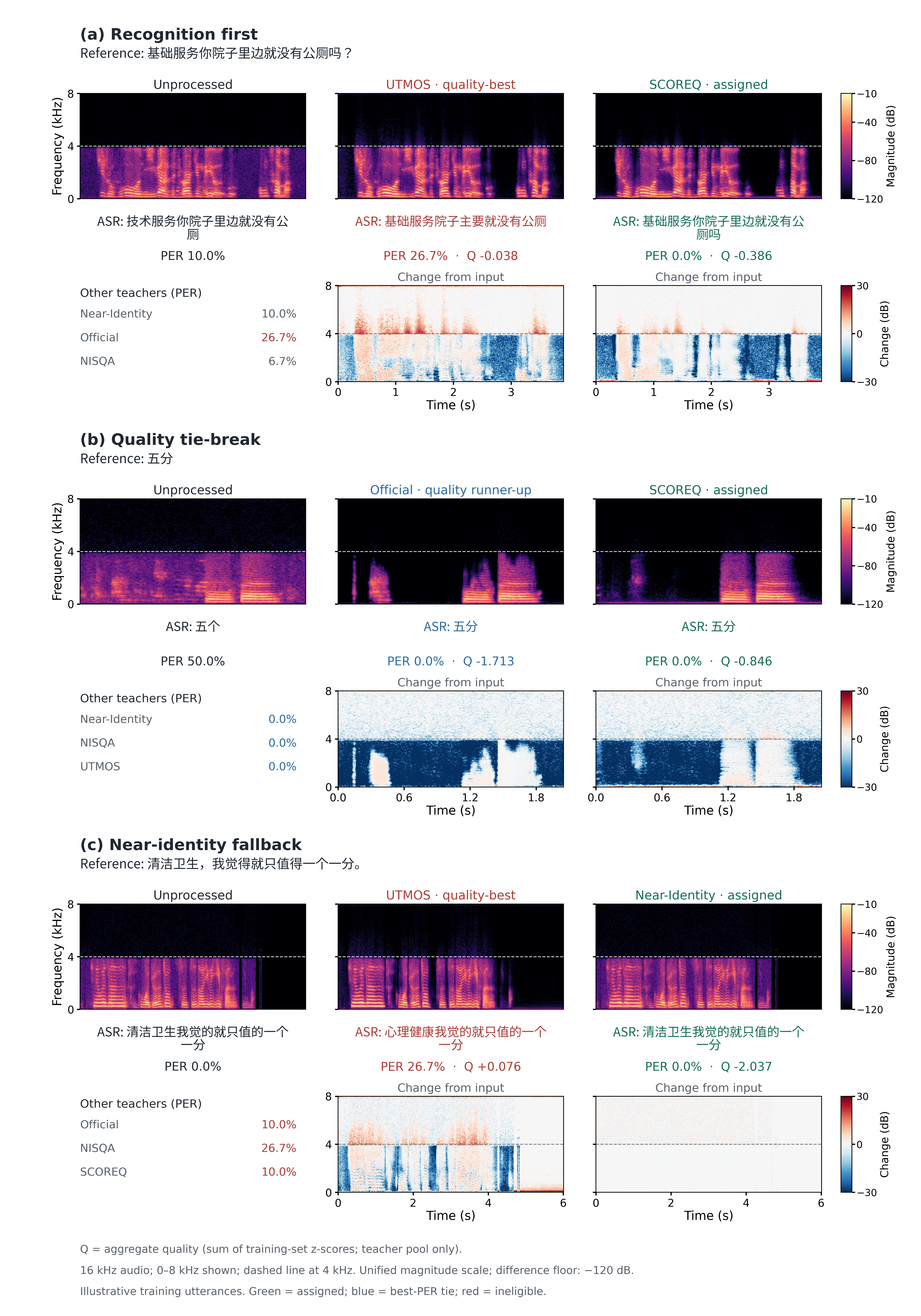}\caption{Examples of offline teacher assignment. In (a), SCOREQ achieves zero PER despite a lower aggregate quality score than UTMOS. In (b), all five teachers correct the recognition error and SCOREQ wins the quality tie-break. In (c), only the near-identity teacher preserves zero PER. All spectrograms use the same scale over 0–8 kHz. The dashed line marks 4 kHz. Difference panels show the change relative to the input.}\end{figure}

\clearpage

\Needspace{5\baselineskip}\subsection*{3.4 Sampling Training Utterances}\phantomsection\addcontentsline{toc}{subsection}{3.4 Sampling Training Utterances}

The assigned teachers differ in both the number of utterances they receive and the recognition improvements on those utterances. For a retained utterance, we define the recognition improvement margin as $m_u=\max\{0,p_0(u)-p_{j^\star(u)}(u)\}$. Let $n_j$ be the number of utterances assigned to teacher $j$. We sample with replacement from the retained set $\mathcal{D}$ according to

\[
P(u)=\frac{w_u}{\sum_{v\in\mathcal{D}}w_v},
\qquad
w_u=\frac{1}{n_{j^\star(u)}}\begin{cases}
\lambda, & j^\star(u)=\mathrm{near\text{-}identity},\\
m_u+\varepsilon, & \text{otherwise}.
\end{cases}
\]

The inverse count corrects for differences in group size. The offset $\varepsilon>0$ gives positive probability to utterances with unchanged PER. We use a constant factor $\lambda>0$ for the near-identity group because preserving a correct recognition result yields zero margin. We normalise the weights across all retained utterances, allowing the total probability of each teacher group to vary.

\Needspace{5\baselineskip}\subsection*{3.5 On-Policy Velocity Distillation}\phantomsection\addcontentsline{toc}{subsection}{3.5 On-Policy Velocity Distillation}

The offline assignment specifies which teacher supervises an utterance. To obtain the training target, we evaluate that teacher at states visited by the student, as in Flow-OPD (Fang et al., 2026). For a segment of utterance $u$, let $Y$ denote the input representation, $E$ the frozen predictor estimate and $c=(E,Y)$ the acoustic conditioning. Starting from $x_0=E+\sigma_e\xi$ with $\xi\sim\mathcal{N}(0,I)$, the student takes $N$ Euler steps,

\[
x_{k+1}=x_k+\frac{1}{N}v_\theta(x_k,t_k,c),
\qquad t_k=k/N,\quad k=0,\ldots,N-1.
\]

We generate this trajectory without gradient tracking. At each step, the student and its assigned teacher receive the same state, time and conditioning. For minibatch $\mathcal{M}$, let $\mathcal{M}_j$ contain the segments assigned to teacher $j$. Write $v_{\theta,k}$ and $v_{j,k}$ for student and teacher predictions at step $k$. The loss is

\[
\mathcal{L}=\frac{1}{N}\sum_{k=0}^{N-1}
\sum_{j:\,|\mathcal{M}_j|>0}
\frac{\operatorname{mean}_{\mathcal{M}_j}|v_{\theta,k}-v_{j,k}|^2}
{\max\{10^{-6},\operatorname{mean}_{\mathcal{M}}|v_{j,k}|\}}.
\]

Both means also average over the coordinates of the velocity field. Each nonempty group contributes one mean squared error, scaled by the teacher's mean absolute velocity over the full minibatch. We update only the student's flow network. At inference, the student starts directly from the predictor estimate and performs the refinement without added noise, teacher selection or ASR.

\Needspace{6\baselineskip}\section*{4. Experimental Setup}\phantomsection\addcontentsline{toc}{section}{4. Experimental Setup}

\Needspace{5\baselineskip}\subsection*{4.1 Telephone Speech Data}\phantomsection\addcontentsline{toc}{subsection}{4.1 Telephone Speech Data}

We use Mandarin telephone speech collected during customer satisfaction surveys. We resample the original 8 kHz narrowband recordings to 16 kHz in advance and use these waveforms directly for student training and evaluation.

The untranscribed pool for reward-based teacher adaptation contains 1,734 recordings totalling 42.6 hours. These recordings are disjoint from all transcribed data. Training draws four-second segments from voice-active regions. The training and development sets contain 2,815 and 314 distinct utterances from 278 and 183 calls, respectively. They share no utterances, but 182 development calls also occur in training. The 560 test utterances come from 52 calls absent from both sets.

\Needspace{5\baselineskip}\subsection*{4.2 Training and Checkpoint Selection}\phantomsection\addcontentsline{toc}{subsection}{4.2 Training and Checkpoint Selection}

We adapt the three reward-based teachers with a learning rate of $5\times10^{-5}$. For each input segment, we sample 16 candidates and normalise their rewards within the group. The NISQA and SCOREQ rewards measure changes from the input score, with a factor of two applied to negative changes. The UTMOS reward uses the output score directly. We use the NISQA, SCOREQ and UTMOS checkpoints at steps 3,113, 2,500 and 10,000, respectively. We train the near-identity teacher separately by supervised fine-tuning and use the checkpoint at step 11,700 for both assignment and distillation.

We initialise the student from the pretrained Stream.FM checkpoint and train for 1,000 steps with AdamW, an initial learning rate of $5\times 10^{-5}$ and a batch size of eight. We crop or repeat utterances to four seconds and use three Euler steps with a training perturbation scale of 0.05. We normalise the velocity loss as in Section 3.5 and use no additional anchoring loss.

We monitor Qwen3-ASR micro-PER on the development set every 25 steps. We exclude checkpoints with micro-PER above 0.35 or more than 80 utterances whose PER increases relative to the input. For each run in Tables 3 and 4, we select the remaining checkpoint with the lowest monitored micro-PER. The five-teacher configuration with $\lambda$ = 0.15 and $\varepsilon$ = 0.05 serves as our reference (step 925). For reporting, we transcribe the exported waveforms again and compare them with unprocessed inputs scored in the same evaluation run.

\Needspace{5\baselineskip}\subsection*{4.3 Recognition and Quality Evaluation}\phantomsection\addcontentsline{toc}{subsection}{4.3 Recognition and Quality Evaluation}

We use Qwen3-ASR-1.7B (Shi et al., 2026) for teacher assignment, checkpoint selection and evaluation. We also evaluate the same student with the six external recognisers listed in Table 2. These include models from the Paraformer (Gao et al., 2022) and FireRedASR (Xu et al., 2026) families. None of the external recognisers contributes to training or checkpoint selection. The reported configurations use no domain hotwords. For Tencent, we pad both ends of each input and enhanced waveform with two seconds of silence.

We remove punctuation and whitespace and strip a fixed set of conversational fillers from recognition hypotheses. We convert Mandarin syllables to tone-free Pinyin initials and finals, omitting empty tokens. Let $R_u$ and $H_u$ denote the resulting reference and hypothesis sequences and $d$ the Levenshtein distance. We use utterance-level PER for assignment and corpus-level micro-PER for evaluation,

\[
p(u)=\frac{d(R_u,H_u)}{|R_u|},
\qquad
\mathrm{micro\text{-}PER}=\frac{\sum_u d(R_u,H_u)}{\sum_u |R_u|}.
\]

A zero PER indicates identical token sequences, which can correspond to different Chinese characters. We count an empty hypothesis against a nonempty reference as deletions. We report changes relative to the unprocessed input, so lower values favour enhancement.

We screen transcripts for consecutive repetitions of the same unit at least four times, spanning at least 16 characters, or 24 characters for units shorter than four characters. When either transcript triggers this rule, we remove the input–output pair only for the affected recogniser and checkpoint. For the reference configuration, this affects one FireRedASR2-AED test pair, for which the recogniser repeats a single character 241 times on the unprocessed input. We use full-utterance enhancement for all quality evaluations and for recognition results in Sections 5.1–5.3. Section 5.4 separately evaluates streaming enhancement with Qwen3-ASR.

\Needspace{6\baselineskip}\section*{5. Results and Discussion}\phantomsection\addcontentsline{toc}{section}{5. Results and Discussion}

\Needspace{5\baselineskip}\subsection*{5.1 Comparison with Individual Teachers}\phantomsection\addcontentsline{toc}{subsection}{5.1 Comparison with Individual Teachers}

Among the systems in Table 1, the reference configuration of REFRAIN achieves the lowest micro-PER under Qwen3-ASR on both the development and test sets. On the test set, each of the five teachers increases micro-PER relative to the unprocessed input, whereas REFRAIN reduces it.

\par\addvspace{8pt}\noindent \begin{minipage}{\linewidth}
\captionof{table}{Qwen3-ASR micro-PER (\%) and reference-free quality scores for individual teachers and REFRAIN. All changes are relative to the unprocessed input. Micro-PER changes are in percentage points. Quality scores are evaluated on the development set.}
\centering\sffamily\fontsize{9.0}{11.2}\selectfont
\setlength{\tabcolsep}{1.8pt}\renewcommand{\arraystretch}{1.0}\begin{tabular*}{\linewidth}{@{\extracolsep{\fill}}lrrrrrrrr@{}}\toprule
\textbf{System} & \textbf{Dev (\%)} & \textbf{Dev $\boldsymbol{\Delta}$} & \textbf{Test (\%)} & \textbf{Test $\boldsymbol{\Delta}$} & \textbf{$\boldsymbol{\Delta}$BAK} & \textbf{$\boldsymbol{\Delta}$NISQA} & \textbf{$\boldsymbol{\Delta}$SCOREQ} & \textbf{$\boldsymbol{\Delta}$UTMOS}\\ \midrule
Unprocessed input & 19.94 & — & 8.82 & — & — & — & — & —\\
\midrule
Pretrained & 19.63 & −0.31 & 11.51 & +2.70 & +0.288 & +0.226 & −0.194 & −0.112\\
NISQA & 20.99 & +1.05 & 12.14 & +3.32 & +0.230 & +0.975 & +0.120 & +0.016\\
SCOREQ & 18.58 & −1.35 & 9.95 & +1.13 & +0.289 & +0.615 & +0.436 & +0.039\\
UTMOS & 20.45 & +0.51 & 10.42 & +1.60 & +0.198 & +0.546 & +0.206 & +0.117\\
Near-identity & 19.71 & −0.23 & 9.41 & +0.59 & 0.000 & −0.002 & +0.001 & 0.000\\
\midrule
\textbf{REFRAIN} & 17.33 & −2.61 & 8.50 & −0.32 & +0.268 & +0.463 & +0.291 & +0.057\\
\bottomrule\end{tabular*}\end{minipage}\par\addvspace{7pt}

Among the five teachers, each reward-adapted model achieves the highest score on its own reward metric on both sets. The reference student improves all four quality scores relative to the unprocessed input on both the development set (Table 1) and the test set (Appendix A, Table 6).

\Needspace{5\baselineskip}\subsection*{5.2 Cross-Recogniser Evaluation}\phantomsection\addcontentsline{toc}{subsection}{5.2 Cross-Recogniser Evaluation}

All six reported external recognisers yield lower micro-PER estimates with the reference student on both sets (Table 2). Baseline error rates and relative reductions are smaller on the test set. Only Tencent’s 95\% call-level bootstrap interval for the test-set change excludes zero (Appendix A).

\par\addvspace{5pt}\noindent\begin{minipage}{\linewidth}
\captionof{table}{Micro-PER on 314 development and 560 test utterances (559 for FireRedASR2-AED). Noisy denotes the unprocessed baseline, $\Delta$ the change in percentage points (pp) and Rel. the relative reduction from that baseline.}
\centering\sffamily\fontsize{9.5}{11.2}\selectfont
\setlength{\tabcolsep}{3.2pt}\renewcommand{\arraystretch}{1.04}
\begin{tabular*}{\linewidth}{@{\extracolsep{\fill}}lrrrrrr@{}}
\toprule
& \multicolumn{3}{c}{\textbf{Development}} & \multicolumn{3}{c}{\textbf{Test}}\\
\cmidrule(lr){2-4}\cmidrule(lr){5-7}
\textbf{Recogniser} & \textbf{Noisy (\%)} & $\boldsymbol{\Delta}$ \textbf{(pp)} & \textbf{Rel. (\%)} & \textbf{Noisy (\%)} & $\boldsymbol{\Delta}$ \textbf{(pp)} & \textbf{Rel. (\%)}\\
\midrule
Qwen3-ASR-1.7B & 19.94 & −2.61 & 13.08 & 8.82 & −0.32 & 3.64\\
\midrule
SeACo-Paraformer-large & 29.81 & −6.62 & 22.21 & 16.87 & −0.27 & 1.60\\
FireRedASR2-AED & 21.40 & −4.83 & 22.58 & 11.76 & −0.18 & 1.53\\
FireRedASR2-LLM & 19.89 & −3.66 & 18.38 & 11.49 & −1.49 & 12.96\\
SenseVoiceSmall & 18.61 & −1.48 & 7.97 & 13.34 & −0.81 & 6.06\\
Fun-ASR-Nano-2512 & 22.57 & −2.81 & 12.46 & 18.65 & −2.08 & 11.15\\
Tencent 16k\_zh\_en & 22.49 & −4.78 & 21.25 & 16.84 & −2.46 & 14.63\\
\bottomrule\end{tabular*}\end{minipage}\par\addvspace{5pt}

\Needspace{5\baselineskip}\subsection*{5.3 Teacher Pool and Sampling}\phantomsection\addcontentsline{toc}{subsection}{5.3 Teacher Pool and Sampling}

Five of the 2,815 training utterances have no eligible teacher. On 2,526 of the 2,810 retained utterances (89.89\%), multiple teachers tie for the lowest PER. Quality scores resolve these ties, but recognition determines which teachers enter the comparison. Selecting solely by aggregate quality across all five teachers (Q5) changes 582 of the 2,810 shared assignments (20.71\%), covering 231 of 284 unique minima and 351 of 2,526 ties. Recognition-guided selection assigns 125 utterances to the near-identity teacher, compared with seven under Q5 (Table 8).

For each ablation in Table 3, we remove one teacher and repeat assignment. All students start from the same Stream.FM checkpoint, including the student trained without the general-purpose teacher.

\par\addvspace{8pt}\noindent \begin{minipage}{\linewidth}
\captionof{table}{Teacher ablations. All values are changes from the unprocessed input. We report Qwen3-ASR micro-PER in percentage points for both sets and quality scores for the development set only.}
\centering\sffamily\fontsize{9.6}{11.8}\selectfont
\begin{tabular*}{\linewidth}{@{\extracolsep{\fill}}lrrrrrrr@{}}\toprule
\textbf{Student} & \textbf{Step} & \textbf{Dev PER} & \textbf{Test PER} & \textbf{BAK} & \textbf{NISQA} & \textbf{SCOREQ} & \textbf{UTMOS}\\ \midrule
\textbf{REFRAIN} & 925 & −2.61 & −0.32 & +0.268 & +0.463 & +0.291 & +0.057\\
\midrule
Without near-identity & 775 & −1.64 & +0.30 & +0.289 & +0.705 & +0.285 & +0.068\\
Without pretrained teacher & 575 & −1.92 & −0.40 & +0.239 & +0.507 & +0.333 & +0.089\\
Without NISQA teacher & 250 & −2.76 & −0.45 & +0.269 & +0.295 & +0.201 & +0.025\\
Without SCOREQ teacher & 925 & −1.33 & −0.26 & +0.207 & +0.367 & +0.177 & +0.049\\
Without UTMOS teacher & 50 & −3.07 & +1.21 & +0.276 & +0.259 & +0.097 & −0.088\\
\bottomrule\end{tabular*}\end{minipage}\par\addvspace{7pt}

\noindent \textbf{Input preservation.} Among the 145 development utterances with zero Qwen3-ASR PER before enhancement, 4 (2.76\%) incur errors with REFRAIN and 13 (8.97\%) with the student trained without the near-identity teacher. The corresponding counts for the 346 test utterances with zero initial PER are 23 (6.65\%) and 33 (9.54\%). Among utterances with nonzero initial PER, errors increase for 17 of 169 development utterances with REFRAIN versus 24 without the near-identity teacher. The difference is smaller on the test set (26 of 214 versus 28).

\noindent \textbf{Teacher composition.} Removing the NISQA teacher yields slightly lower micro-PER on both sets but smaller gains in NISQA, SCOREQ and UTMOS. Removing the UTMOS teacher gives the largest development-set micro-PER reduction among the ablations, yet test micro-PER rises above the unprocessed baseline. The assignment rule allows the teacher pool to vary with the enhancement behaviours of interest.

\begingroup
\fontsize{10.4}{12.2}\selectfont
\setlength{\parskip}{1pt}
\titlespacing*{\subsection}{0pt}{6pt}{2pt}
\titlespacing*{\section}{0pt}{7pt}{2pt}
\captionsetup{font=footnotesize,skip=3pt}
The first four runs in Table 4 vary sampling while keeping teacher assignments fixed. To compare assignment rules, EQ (325) and Q5 (375) use the same five teachers, equal teacher shares and uniform sampling within groups. Q5 uses quality alone for assignment and Qwen3-ASR for checkpoint selection.

\par\addvspace{4pt}\noindent\begin{minipage}{\linewidth}
\captionof{table}{Teacher assignment and sampling. $\Delta$PER denotes the Qwen3-ASR micro-PER change in percentage points. Quality changes are for the development set. The near-identity group is sampled uniformly. The sampling column describes the other groups. Equal shares give each teacher a probability of 1/5.}
\centering\sffamily\fontsize{8}{10}\selectfont
\renewcommand{\arraystretch}{1.02}\setlength{\tabcolsep}{1.5pt}
\begin{tabular*}{\linewidth}{@{\extracolsep{\fill}}lrrrrrrrrrr@{}}\toprule
\textbf{Step} & \textbf{Assignment} & \textbf{Shares} & \textbf{$\lambda$} & \textbf{Sampling} & \textbf{Dev $\Delta$PER} & \textbf{Test $\Delta$PER} & \textbf{$\Delta$BAK} & \textbf{$\Delta$NISQA} & \textbf{$\Delta$SCOREQ} & \textbf{$\Delta$UTMOS}\\\midrule
925 & Recognition & Variable & 0.15 & Margin & −2.61 & −0.32 & +0.268 & +0.463 & +0.291 & +0.057\\
750 & Recognition & Variable & 0.30 & Margin & −2.35 & −0.92 & +0.228 & +0.293 & +0.229 & +0.038\\
\midrule 725 & Recognition & Equal & — & Margin & −2.22 & −0.30 & +0.246 & +0.588 & +0.347 & +0.114\\
325 & Recognition & Equal & — & Uniform & −1.23 & 0.00 & +0.255 & +0.591 & +0.248 & +0.072\\
\midrule 375 & Quality only & Equal & — & Uniform & −1.51 & +0.82 & +0.256 & +0.598 & +0.300 & +0.089\\
\bottomrule\end{tabular*}\end{minipage}\par\addvspace{4pt}

A higher $\lambda$ gives a larger test micro-PER reduction but smaller quality gains. With equal shares, margin weighting improves Qwen3-ASR micro-PER over uniform sampling on both sets. Rankings vary by recogniser (Table 7). Q5 slightly outperforms EQ on all four quality metrics on both sets (Tables 4 and 6). Q5 also yields lower development micro-PER, but test micro-PER rises by 0.82 percentage points for Q5 and remains unchanged for EQ.

\Needspace{5\baselineskip}\subsection*{5.4 Streaming Inference and Service Latency}\phantomsection\addcontentsline{toc}{subsection}{5.4 Streaming Inference and Service Latency}

We process each utterance frame by frame with the checkpoints from Table 1 and concatenate the outputs before Qwen3-ASR transcription. REFRAIN yields the lowest micro-PER in Table 5 on both sets in both modes. With streaming enhancement, each teacher increases test micro-PER relative to the input.

\par\addvspace{4pt}\noindent\begin{minipage}{\linewidth}
\captionof{table}{Qwen3-ASR micro-PER (\%) for full-utterance and streaming enhancement. Full denotes full-utterance processing.}
\centering\sffamily\fontsize{9}{10}\selectfont
\renewcommand{\arraystretch}{1.02}\setlength{\tabcolsep}{1.5pt}
\begin{tabular*}{\linewidth}{@{\extracolsep{\fill}}lrrrr@{}}\toprule
\textbf{System} & \textbf{Dev · Full} & \textbf{Dev · Streaming} & \textbf{Test · Full} & \textbf{Test · Streaming}\\\midrule
Unprocessed input & 19.94 & 19.94 & 8.82 & 8.82\\
\midrule General-purpose & 19.63 & 20.58 & 11.51 & 11.69\\
NISQA & 20.99 & 21.70 & 12.14 & 13.13\\
SCOREQ & 18.58 & 19.79 & 9.95 & 10.06\\
UTMOS & 20.45 & 20.58 & 10.42 & 9.96\\
Near-identity & 19.71 & 20.09 & 9.41 & 9.41\\
\midrule REFRAIN (925) & 17.33 & 17.05 & 8.50 & 8.23\\
\bottomrule\end{tabular*}\end{minipage}\par\addvspace{4pt}

We measured throughput and first-output latency for a single WebSocket stream on one NVIDIA A100 using three Euler steps. The timing and recognition tests used different student checkpoints. With CUDA Graphs and unpaced input, the service processed 30 utterances at 1.13$\times$ real time, corresponding to a real-time factor of approximately 0.88 (elapsed time divided by audio duration).

With 20 ms packets delivered in real time and a 16 ms model hop, the service buffered at least 20 ms before emitting 32 ms of audio. Across 314 development utterances, the time from the first input packet to receipt of the first output averaged 35.3 ms (median 34.7 ms, P95 38.7 ms, P99 43.1 ms). Simulated playback had no underruns. The paced rate of 1.00$\times$ includes input waits.

\Needspace{5\baselineskip}\subsection*{5.5 Limitations and Future Work}\phantomsection\addcontentsline{toc}{subsection}{5.5 Limitations and Future Work}

Our test set covers 52 unseen calls from one Mandarin telephone application. For full-utterance enhancement, six of seven call-level confidence intervals include zero. More calls would allow more precise estimates. We evaluated streaming enhancement with Qwen3-ASR alone. Future work could vary the amount of transcribed speech and explore other objectives requiring no paired clean references, alternative teacher pools and sampling schemes.

\Needspace{5\baselineskip}\section*{6. Conclusion}\phantomsection\addcontentsline{toc}{section}{6. Conclusion}

REFRAIN uses limited transcripts to select which enhancement behaviours a single streaming student learns from diverse teachers. Inference requires neither ASR nor teacher selection. Under Qwen3-ASR, the student yields lower micro-PER estimates than the input and each teacher in both enhancement modes on both sets. With full-utterance enhancement, all six reported external recognisers yield lower test micro-PER estimates and all four reference-free quality scores improve on both sets.

These findings suggest that diverse enhancement behaviours can provide useful supervision for recognition-oriented speech enhancement even when the individual teachers offer limited recognition benefits in isolation.

\endgroup\clearpage
\Needspace{5\baselineskip}\section*{References}\phantomsection\addcontentsline{toc}{section}{References}

\begingroup\setlength{\parskip}{0pt}\fontsize{8.8}{9.6}\selectfont
{\interlinepenalty=10000\hangindent=1.5em\noindent Araki, S., Yamamoto, A., Ochiai, T., Arai, K., Ogawa, A., Nakatani, T., Irino, T. (2023). Impact of residual noise and artifacts in speech enhancement errors on intelligibility of human and machine. Interspeech 2023, 2503–2507.\par}
{\interlinepenalty=10000\hangindent=1.5em\noindent Berdoz, F., Lanzendörfer, L. A., Asonitis, A., Wattenhofer, R. (2026). Post-training speech enhancement language models with perceptual rewards. Interspeech 2026.\par}
{\interlinepenalty=10000\hangindent=1.5em\noindent Fang, Z., Huang, W., Zeng, Y., Zhao, Y., Chen, S., Feng, K., Lin, Y., Chen, L., Chen, Z., Cao, S., Zhao, F. (2026). Flow-OPD: On-policy distillation for flow matching models. arXiv:2605.08063.\par}
{\interlinepenalty=10000\hangindent=1.5em\noindent Fu, S.-W., Liao, C.-F., Tsao, Y., Lin, S.-D. (2019). MetricGAN: Generative adversarial networks based black-box metric scores optimization for speech enhancement. Proceedings of the 36th International Conference on Machine Learning, PMLR 97, 2031–2041.\par}
{\interlinepenalty=10000\hangindent=1.5em\noindent Fu, S.-W., Yu, C., Hung, K.-H., Ravanelli, M., Tsao, Y. (2022). MetricGAN-U: Unsupervised speech enhancement/dereverberation based only on noisy/reverberated speech. ICASSP 2022, 7412–7416.\par}
{\interlinepenalty=10000\hangindent=1.5em\noindent Gao, Y., Parcollet, T., Lane, N. D. (2021). Distilling knowledge from ensembles of acoustic models for joint CTC-attention end-to-end speech recognition. IEEE ASRU 2021, 138–145.\par}
{\interlinepenalty=10000\hangindent=1.5em\noindent Gao, Z., Zhang, S., McLoughlin, I., Yan, Z. (2022). Paraformer: Fast and accurate parallel transformer for non-autoregressive end-to-end speech recognition. Interspeech 2022, 2063–2067.\par}
{\interlinepenalty=10000\hangindent=1.5em\noindent Hao, X., Su, X., Wang, Z., Zhang, Q., Xu, H., Gao, G. (2020). SNR-based teachers-student technique for speech enhancement. IEEE ICME 2020. doi:10.1109/ICME46284.2020.9102846.\par}
{\interlinepenalty=10000\hangindent=1.5em\noindent Iwamoto, K., Ochiai, T., Delcroix, M., Ikeshita, R., Sato, H., Araki, S., Katagiri, S. (2022). How bad are artifacts?: Analyzing the impact of speech enhancement errors on ASR. Interspeech 2022, 5418–5422.\par}
{\interlinepenalty=10000\hangindent=1.5em\noindent Iwamoto, K., Ochiai, T., Delcroix, M., Ikeshita, R., Sato, H., Araki, S., Katagiri, S. (2024). How does end-to-end speech recognition training impact speech enhancement artifacts? ICASSP 2024, 11031–11035.\par}
{\interlinepenalty=10000\hangindent=1.5em\noindent Kim, D., Choi, J.-W. (2026). DISPATCH: Distilling selective patches for speech enhancement. ICASSP 2026.\par}
{\interlinepenalty=10000\hangindent=1.5em\noindent Lee, G. W., Kim, H. K., Kong, D.-J. (2024). Knowledge distillation-based training of speech enhancement for noise-robust automatic speech recognition. IEEE Access, 12, 72707–72720.\par}
{\interlinepenalty=10000\hangindent=1.5em\noindent Lee, S., Cheong, S., Han, S., Shin, J. W. (2025). FlowSE: Flow matching-based speech enhancement. ICASSP 2025, 1–5.\par}
{\interlinepenalty=10000\hangindent=1.5em\noindent Li, H., Hou, N., Hu, Y., Yao, J., Siniscalchi, S. M., Zhuang, X., Ye, D., Yang, W., Chng, E. S. (2026). Aligning generative speech enhancement with perceptual feedback. ICASSP 2026. arXiv:2507.09929.\par}
{\interlinepenalty=10000\hangindent=1.5em\noindent Mittag, G., Naderi, B., Chehadi, A., Möller, S. (2021). NISQA: A deep CNN-self-attention model for multidimensional speech quality prediction with crowdsourced datasets. Interspeech 2021, 2127–2131.\par}
{\interlinepenalty=10000\hangindent=1.5em\noindent Ochiai, T., Iwamoto, K., Delcroix, M., Ikeshita, R., Sato, H., Araki, S., Katagiri, S. (2024). Rethinking processing distortions: Disentangling the impact of speech enhancement errors on speech recognition performance. IEEE/ACM Transactions on Audio, Speech, and Language Processing, 32, 3589–3602.\par}
{\interlinepenalty=10000\hangindent=1.5em\noindent Ragano, A., Skoglund, J., Hines, A. (2024). SCOREQ: Speech quality assessment with contrastive regression. NeurIPS 2024. arXiv:2410.06675.\par}
{\interlinepenalty=10000\hangindent=1.5em\noindent Reddy, C. K. A., Gopal, V., Cutler, R. (2022). DNSMOS P.835: A non-intrusive perceptual objective speech quality metric to evaluate noise suppressors. ICASSP 2022, 886–890.\par}
{\interlinepenalty=10000\hangindent=1.5em\noindent Richter, J., Boeddeker, C., Masuyama, Y., Saijo, K., Klement, D., Wichern, G., Le Roux, J. (2026). Transcript-supervised post-training of generative speech enhancement on real recordings via Reinforce Adjoint Matching. arXiv:2609.29405.\par}
{\interlinepenalty=10000\hangindent=1.5em\noindent Richter, J., Welker, S., Lemercier, J.-M., Lay, B., Gerkmann, T. (2023). Speech enhancement and dereverberation with diffusion-based generative models. IEEE/ACM Transactions on Audio, Speech, and Language Processing, 31, 2351–2364.\par}
{\interlinepenalty=10000\hangindent=1.5em\noindent Saeki, T., Xin, D., Nakata, W., Koriyama, T., Takamichi, S., Saruwatari, H. (2022). UTMOS: UTokyo-SaruLab system for VoiceMOS Challenge 2022. Interspeech 2022, 4521–4525.\par}
{\interlinepenalty=10000\hangindent=1.5em\noindent Sato, H., Ochiai, T., Delcroix, M., Kinoshita, K., Kamo, N., Moriya, T. (2022). Learning to enhance or not: Neural network-based switching of enhanced and observed signals for overlapping speech recognition. ICASSP 2022, 6287–6291.\par}
{\interlinepenalty=10000\hangindent=1.5em\noindent Sato, H., Ochiai, T., Delcroix, M., Kinoshita, K., Moriya, T., Kamo, N. (2021). Should we always separate?: Switching between enhanced and observed signals for overlapping speech recognition. Interspeech 2021, 1149–1153.\par}
{\interlinepenalty=10000\hangindent=1.5em\noindent Sawata, R., Kashiwagi, Y., Takahashi, S. (2022). Improving character error rate is not equal to having clean speech: Speech enhancement for ASR systems with black-box acoustic models. ICASSP 2022, 991–995.\par}
{\interlinepenalty=10000\hangindent=1.5em\noindent Shao, Z., Wang, P., Zhu, Q., Xu, R., Song, J., Bi, X., Zhang, H., Zhang, M., Li, Y. K., Wu, Y., Guo, D. (2024). DeepSeekMath: Pushing the Limits of Mathematical Reasoning in Open Language Models. arXiv:2402.03300.\par}
{\interlinepenalty=10000\hangindent=1.5em\noindent Shen, Y.-L., Huang, C.-Y., Wang, S.-S., Tsao, Y., Wang, H.-M., Chi, T.-S. (2019). Reinforcement learning based speech enhancement for robust speech recognition. ICASSP 2019, 6750–6754.\par}
{\interlinepenalty=10000\hangindent=1.5em\noindent Shi, X., Wang, X., Guo, Z., Wang, Y., Zhang, P., Zhang, X., Guo, Z., Hao, H., Xi, Y., Yang, B., Xu, J., Zhou, J., Lin, J. (2026). Qwen3-ASR Technical Report. arXiv:2601.21337.\par}
{\interlinepenalty=10000\hangindent=1.5em\noindent Thakker, M., Eskimez, S. E., Yoshioka, T., Wang, H. (2022). Fast real-time personalized speech enhancement: End-to-end enhancement network (E3Net) and knowledge distillation. Interspeech 2022, 991–995.\par}
{\interlinepenalty=10000\hangindent=1.5em\noindent Tzinis, E., Adi, Y., Ithapu, V. K., Xu, B., Smaragdis, P., Kumar, A. (2022). RemixIT: Continual self-training of speech enhancement models via bootstrapped remixing. IEEE Journal of Selected Topics in Signal Processing, 16(6), 1329–1341.\par}
{\interlinepenalty=10000\hangindent=1.5em\noindent Wang, H., Tian, B., Jiang, Y., Pan, Z., Zhao, S., Ma, B., Chen, D., Li, X. (2026). FlowSE-GRPO: Training flow matching speech enhancement via online reinforcement learning. ICASSP 2026. arXiv:2601.16483.\par}
{\interlinepenalty=10000\hangindent=1.5em\noindent Wang, K.-C., Li, Y.-J., Chen, W.-L., Chen, Y.-W., Wang, Y.-C., Yeh, P.-C., Zhang, C., Tsao, Y. (2024). Bridging the gap: Integrating pre-trained speech enhancement and recognition models for robust speech recognition. arXiv:2406.12699.\par}
{\interlinepenalty=10000\hangindent=1.5em\noindent Wang, Q., Lee, K. A., Koshinaka, T., Okabe, K., Yamamoto, H. (2021). Task-aware warping factors in mask-based speech enhancement. EUSIPCO 2021, 476–480.\par}
{\interlinepenalty=10000\hangindent=1.5em\noindent Wang, W., Zhang, W., Lin, S., Qian, Y. (2022). Text-informed knowledge distillation for robust speech enhancement and recognition. ISCSLP 2022, 334–338.\par}
{\interlinepenalty=10000\hangindent=1.5em\noindent Wang, Z., Liu, Z., Zhu, X., Zhu, Y., Liu, M., Chen, J., Xiao, L., Weng, C., Xie, L. (2025). FlowSE: Efficient and high-quality speech enhancement via flow matching. Interspeech 2025, 4858–4862.\par}
{\interlinepenalty=10000\hangindent=1.5em\noindent Welker, S., Lay, B., Hillemann, M., Peer, T., Gerkmann, T. (2026). Real-time streamable generative speech restoration with flow matching. IEEE Transactions on Audio, Speech and Language Processing, 34, 3087–3101.\par}
{\interlinepenalty=10000\hangindent=1.5em\noindent Xu, K., Jia, Y., Huang, K., Chen, J., Li, W., Liu, K., Xie, F.-L., Tang, X., Hu, Y. (2026). FireRedASR2S: A state-of-the-art industrial-grade all-in-one automatic speech recognition system. arXiv:2603.10420.\par}

\endgroup\clearpage

\Needspace{5\baselineskip}\fontsize{10.4}{12}\selectfont
\captionsetup{font=footnotesize,skip=3pt}
\section*{Appendix A. Additional Analyses}\phantomsection\addcontentsline{toc}{section}{Appendix A. Additional Analyses}

\par\addvspace{4pt}\noindent\begin{minipage}{\linewidth}
\captionof{table}{Reference-free quality scores on the 560 test utterances. The first five systems below the input are individual teachers. Student labels include checkpoint steps from Table 4. Changes from the input are computed before rounding.}
\centering\sffamily\fontsize{9}{10}\selectfont
\renewcommand{\arraystretch}{1.02}\setlength{\tabcolsep}{1.5pt}
\begin{tabular*}{\linewidth}{@{\extracolsep{\fill}}lrrrrrrrr@{}}\toprule
\textbf{System} & \textbf{BAK} & \textbf{$\Delta$} & \textbf{NISQA} & \textbf{$\Delta$} & \textbf{SCOREQ} & \textbf{$\Delta$} & \textbf{UTMOS} & \textbf{$\Delta$}\\\midrule
Unprocessed input & 3.675 & — & 2.358 & — & 2.211 & — & 1.867 & —\\
\midrule General-purpose & 3.929 & +0.254 & 2.578 & +0.221 & 2.050 & −0.161 & 1.792 & −0.076\\
NISQA & 3.880 & +0.206 & 3.341 & +0.983 & 2.339 & +0.128 & 1.900 & +0.032\\
SCOREQ & 3.926 & +0.251 & 2.955 & +0.597 & 2.700 & +0.489 & 1.943 & +0.075\\
UTMOS & 3.858 & +0.184 & 3.004 & +0.647 & 2.444 & +0.233 & 2.019 & +0.151\\
Near-identity & 3.675 & +0.001 & 2.357 & −0.001 & 2.212 & +0.001 & 1.868 & 0.000\\
\midrule REFRAIN (925) & 3.899 & +0.225 & 2.808 & +0.451 & 2.495 & +0.283 & 1.931 & +0.064\\
$\lambda$ = 0.30 (750) & 3.864 & +0.190 & 2.651 & +0.293 & 2.424 & +0.213 & 1.915 & +0.048\\
Equal, margin (725) & 3.881 & +0.206 & 2.983 & +0.625 & 2.542 & +0.331 & 1.984 & +0.117\\
EQ (325) & 3.897 & +0.222 & 2.961 & +0.603 & 2.470 & +0.258 & 1.959 & +0.091\\
Q5 (375) & 3.898 & +0.223 & 2.978 & +0.621 & 2.503 & +0.292 & 1.974 & +0.106\\
\bottomrule\end{tabular*}\end{minipage}\par\addvspace{4pt}

\par\addvspace{4pt}\noindent\begin{minipage}{\linewidth}
\captionof{table}{Test micro-PER changes in percentage points for the four recognition-guided sampling configurations in Table 4. Negative values indicate lower error than the corresponding unprocessed baseline.}
\centering\sffamily\fontsize{9}{10}\selectfont
\renewcommand{\arraystretch}{1.02}\setlength{\tabcolsep}{1.5pt}
\begin{tabular*}{\linewidth}{@{\extracolsep{\fill}}lrrrr@{}}\toprule
\textbf{Recogniser} & \textbf{$\lambda$ = 0.15 (925)} & \textbf{$\lambda$ = 0.30 (750)} & \textbf{Equal, margin (725)} & \textbf{EQ (325)}\\\midrule
Qwen3-ASR-1.7B & −0.32 & −0.92 & −0.30 & 0.00\\
\midrule SeACo-Paraformer-large & −0.27 & +0.53 & −0.19 & +1.23\\
FireRedASR2-AED & −0.18 & −1.28 & −0.12 & −0.82\\
FireRedASR2-LLM & −1.49 & −1.48 & −1.68 & −1.50\\
SenseVoiceSmall & −0.81 & −1.21 & −0.99 & −0.73\\
Fun-ASR-Nano-2512 & −2.08 & −1.58 & −2.50 & −1.32\\
Tencent 16k\_zh\_en & −2.46 & −1.57 & −2.28 & −2.32\\
\bottomrule\end{tabular*}\end{minipage}\par\addvspace{4pt}

All FireRedASR2-AED results use the same 559 test utterances after the exclusion described in Section 4.3. Tencent transcribed EQ in a separate run. Its unprocessed micro-PER was 16.75\% for EQ and 16.84\% for the other three configurations. We compute each change against the baseline from the same run.

The reference student and the equal-share student with margin weighting both yield lower test micro-PER estimates than the unprocessed input with all seven recognisers. Increasing $\lambda$ to 0.30 gives the largest reductions with Qwen3-ASR, FireRedASR2-AED and SenseVoiceSmall but increases micro-PER with SeACo.

\subsection*{Uncertainty across calls}

We resample the 52 test calls with replacement, keeping input and enhanced recordings paired, and recompute the change in corpus micro-PER for the reference student. The 95\% bootstrap intervals in percentage points are [−2.70, +1.49] for Qwen3-ASR, [−3.98, +4.08] for SeACo, [−2.40, +1.30] for FireRedASR2-AED, [−3.68, +0.04] for FireRedASR2-LLM, [−3.03, +0.70] for SenseVoiceSmall, [−7.14, +1.38] for Fun-ASR-Nano and [−5.52, −0.25] for Tencent. For Tencent, we use 10,000 replicates (seed 42) and the 2.5th and 97.5th percentiles.

\subsection*{Effect of recognition on teacher assignment}

\par\addvspace{4pt}\noindent\begin{minipage}{\linewidth}
\captionof{table}{Training assignments by teacher. Ties count utterances assigned after a tie for the lowest PER.}
\centering\sffamily\fontsize{9}{10}\selectfont
\renewcommand{\arraystretch}{1.02}\setlength{\tabcolsep}{1.5pt}
\begin{tabular*}{\linewidth}{@{\extracolsep{\fill}}lrrrr@{}}\toprule
\textbf{Teacher} & \textbf{Recognition-guided} & \textbf{Ties} & \textbf{Tie rate} & \textbf{Quality only}\\\midrule
General-purpose & 91 & 48 & 52.75\% & 31\\
Near-identity & 125 & 24 & 19.20\% & 7\\
NISQA & 793 & 764 & 96.34\% & 919\\
SCOREQ & 1,123 & 1,059 & 94.30\% & 1,226\\
UTMOS & 678 & 631 & 93.07\% & 632\\
\midrule Total assigned & 2,810 & 2,526 & 89.89\% & 2,815\\
\bottomrule\end{tabular*}\end{minipage}\par\addvspace{4pt}

Across all 2,815 training utterances, selecting the lowest-PER teacher per utterance using the transcripts yields 12.22\% micro-PER, compared with 16.80\% for the best individual teacher (SCOREQ).

\end{document}